\documentclass[pra,amsmath,preprintnumbers,amssymb,aps,superscriptaddress,twocolumn]{revtex4-2}

\usepackage{graphicx}
\usepackage{subfigure}
\usepackage{multirow}
\usepackage{cancel}
\usepackage{xcolor}
\usepackage{comment}
\usepackage{enumerate}

\usepackage{hyperref}
\usepackage[all]{hypcap}
\hypersetup{colorlinks=True,allcolors=blue}

\usepackage{longtable}
\usepackage{dcolumn}   % Align table columns on decimal point

\usepackage{bm}        % bold math
\usepackage{bbm}        
\usepackage{amsfonts}  % Common math fonts
\usepackage{amsmath}   % Common math functions
\usepackage{amssymb}   % Common math symbols
\usepackage[dvipsnames]{xcolor}
\usepackage{braket}

\newcommand{\avg}[1]{\left\langle #1\right\rangle}

\begin{document}

\title{Noise-protected quantum state transfer between distant 
nodes in a quantum network}

\author{Syeda Aliya Batool}

\affiliation{Technical University of Munich, TUM School of Natural Sciences, Physics Department, 85748 Garching, Germany}
    \affiliation{Walther-Meißner-Institut, Bayerische Akademie der Wissenschaften, 85748 Garching, Germany}
    \affiliation{Munich Center for Quantum Science and Technology (MCQST), 80799 Munich, Germany}

\author{Iñigo Arrazola}
\affiliation{EHU Quantum Center, University of the Basque Country (EHU), 48940 Leioa, Spain}

\affiliation{Department of Physics, University of the Basque Country (EHU), 48080 Bilbao, Spain}

\author{Peter Rabl}

   \affiliation{Technical University of Munich, TUM School of Natural Sciences, Physics Department, 85748 Garching, Germany}
    \affiliation{Walther-Meißner-Institut, Bayerische Akademie der Wissenschaften, 85748 Garching, Germany}
    \affiliation{Munich Center for Quantum Science and Technology (MCQST), 80799 Munich, Germany}
    
\date{\today}

\begin{abstract}  
Low-frequency noise and slow parameter drifts represent a major practical limitation for many quantum information processing technologies. While dynamical decoupling techniques are widely employed to mitigate such effects in stationary qubits, low-frequency noise still remains a significant obstacle for long-distance quantum communication, where it impacts the conversion between stationary and propagating photonic quantum states. To address this open problem, we investigate two complementary noise-mitigation strategies based on continuous and pulsed dynamical decoupling techniques. The two approaches target different experimental regimes and, taken together, provide a broadly applicable framework to protect qubit-photon interfaces against quasistatic frequency shifts, while retaining control over the shape of the emitted and reabsorbed photonic wavepackets. Our results provide practical guidelines for implementing noise-resilient qubit-photon interfaces and establish a pathway toward robust, high-fidelity quantum state transfer in long-distance quantum networks.
\end{abstract}

\maketitle

\section{Introduction}

The ability to transfer quantum information between distant nodes of a large-scale quantum network is a fundamental requirement for many distributed quantum computing and quantum communication applications~\cite{Kimble:2008,Northup:2014,Wehner:2018}. As shown in a seminal paper by Cirac {\it et al}.~\cite{Cirac:1997}, such a transfer can be realized through the controlled emission and reabsorption of single photons, which serve as flying qubits capable of faithfully transmitting quantum states over sufficiently long distances. This approach requires efficient and tunable interfaces between stationary qubits and propagating photons, which permit precise control over the temporal mode of the emitted photon~\cite{Keller:2004,Yao:2005,Korotkov:2011,Stannigel:2011,Stute:2012,Yin:2013,Pechal:2014,Vogell:2017,Morin:2019,Reiserer:2022,Penas:2022,Xiang:2023,Miyamura:2025,Jiang:2026,HernandezAnton:2026}. Using such qubit-photon interfaces, the implementation of quantum state-transfer protocols has already been demonstrated using photons in both the optical~\cite{Ritter:2012} and microwave~\cite{Kurpiers:2018,Axline:2018,CampagneIbarcq2018,Zhong:2019,Magnard:2020,Almanakly:2025} domains, and similar schemes have also been realized over shorter distances using propagating phonons as quantum communication channels~\cite{Bienfait:2019}.

Traditionally, both the theoretical analysis of quantum state-transfer protocols and experimental efforts to optimize qubit–photon interfaces have focused primarily on suppressing unwanted decay channels and Markovian dephasing as a major source of imperfections (see, for example, Refs.~\cite{Pellizzari:1997,vanEnk:1999,Gorshkov:2007,Vogell:2017,Reiserer:2022,KollathBonig:2024}). Indeed, for atomic light–matter interfaces, efficiently channeling the emission of a single atom into a designated cavity or waveguide mode remains experimentally demanding~\cite{Goban:2014,Reiserer:2015,Schupp:2021,Reiserer:2022,GonzalezTudela:2024,Buki:2026}. In many other platforms, however, a distinct limitation arises from ubiquitous low-frequency noise~\cite{Yan:2012,Paladino:2014} and quasistatic, yet unknown, parameter drifts. In particular, in solid-state systems, such fluctuations can originate from magnetic or charge impurities and local strain variations~\cite{Kuhlmann:2013,Thoma:2016,Sukachev:2017,Nguyen:2019,Schlor:2019,Struck:2020,Wolfowicz:2021}, leading to qubit dephasing and spectral diffusion of the emitted photon wave packet. 

While dynamical decoupling (DD) techniques can efficiently mitigate these effects when the qubits are idle~\cite{Viola:1999,Cai:2012,Barfuss:2015,Miao:2020,Zaporski:2023,Ourari:2023,Ezzell:2023,Senkalla:2024,Manetsch:2025,Tsoukalas:2026,Cornell:2026,Roggors:2026}, or during intervals between successive photon
emissions~\cite{Thomas:2022,Meng:2024,Huet:2026}, they also significantly perturb the light--matter interaction that governs photon emission and absorption~\cite{Pryadko:2008}. For the bare emission of photons from a fluctuating two-level system,  Fotso {\it et al.}~\cite{Fotso:2016} predicted that a few fast DD pulses can mitigate spectral diffusion and thereby improve photon indistinguishability~\cite{Fotso:2019}. This could benefit heralded entanglement schemes based on photon interference~\cite{Cabrillo:1999,Simon:2003,Barrett:2005,Childress:2005}, which have been experimentally demonstrated for a variety of solid-state qubits~\cite{Bernien:2013,Delteil:2016,Stockill:2017,Humphreys:2018,Hermans:2022,Stolk:2024,Ruskuc:2025,Stas:2026,Waas:2026}. In such schemes, the photon detection time can also be used to correct the phase error induced by spectral diffusion in the heralded spin state~\cite{Ruskuc:2025,Uysal:2024}.

In this work, we address the challenge of dynamically protecting light–matter interfaces against low-frequency noise while preserving their ability to implement high-fidelity deterministic quantum-state-transfer protocols. Previous studies have already shown that the coupling of qubits to a single, isolated cavity mode can be combined with DD techniques that suppress low-frequency noise while preserving the underlying Jaynes–Cummings (JC) interaction. One approach relies on pulsed dynamical decoupling (PDD), in which the system evolution is interspersed with an appropriately designed sequence of fast $\pi$-rotations~\cite{Beaudoin:2017,Groszkowski:2022,Arrazola:2025,Yuvarajan:2026}. Alternatively, continuous dynamical decoupling (CDD) can be used to engineer an effective JC interaction between the cavity mode and the dressed states of a strongly driven qubit~\cite{Rabl:2009,Bermudez:2012,Tan:2013,Harty:2016,Cao:2017,Guo:2018,Lu:2022,Srinivasa:2024,Arrazola:2024,Nunnerich:2025}. Extending these concepts to qubit–photon interfaces, however, introduces an additional challenge: the relevant photonic mode is no longer isolated but decays into a broadband photonic channel. Any suitable DD scheme for quantum state transfer must therefore be compatible with photon decay and retain the ability to precisely shape the emitted wave packet.

Based on a generic model of a two-node quantum network, we propose and analyze two complementary DD strategies for protecting quantum-state transfer against quasistatic noise, using both continuous and pulsed driving schemes. The two approaches target different experimental parameter regimes, determined primarily by the relation between the cavity decay rate and the maximum Rabi frequency at which the qubits can be driven. Through exact numerical simulations and approximate analytical estimates of the residual transfer error, we evaluate the performance of both schemes and identify the optimal driving conditions. Our analysis shows that both approaches can substantially enhance the state-transfer fidelity and, taken together, provide a broadly applicable framework for realizing noise-protected qubit-photon interfaces for a variety of high-fidelity quantum communication protocols.

 The remainder of this paper is organized as follows. In Sec. II, we introduce the theoretical model of two cascaded qubit-photon interfaces and discuss the importance of dephasing errors induced by low-frequency qubit noise. In Sec. III, we present a CDD protocol and evaluate its effectiveness in mitigating decoherence during state transfer. Section IV is devoted to a PDD scheme, which is most relevant in the broad-cavity regime. In Sec. V, we compare the performance of the continuous and pulsed dynamical decoupling schemes and summarize the main results. Additional technical details and derivations are provided in the appendices.

\section{Quantum state transfer in a noisy quantum network}\label{sec:one}

\begin{figure}
\centering
\includegraphics[width=\columnwidth]{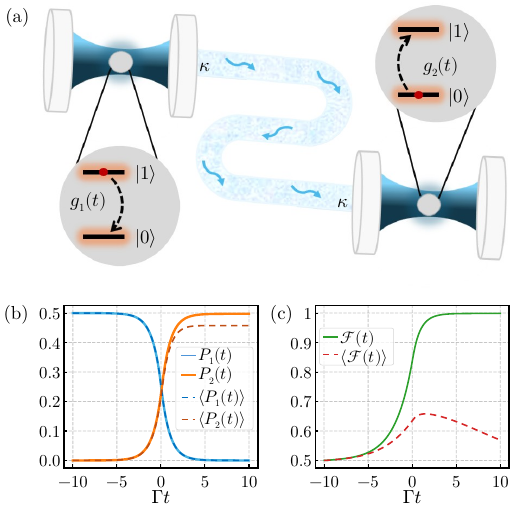}
\caption{
(a) Schematic of a cascaded two-node quantum network. Each node consists of a qubit coupled to a single cavity mode with time-dependent couplings $g_1(t)$ and $g_2(t)$. The cavities decay into a common, unidirectional waveguide with the same rate $\kappa$. (b) Excited-state populations of the two qubits, shown in the absence of noise $P_j(t)$ (solid curves) and averaged over random, quasistatic frequency shifts, $\langle P_j(t)\rangle$ (dashed curves). (c) Plot of the ideal (solid curve) and noise-averaged (dashed curve) state-transfer fidelity during the transfer process. In both plots we have assumed $\kappa/g=10$ and $T_2^*=10/\Gamma$, and a pulse shape defined in Eq.~\eqref{eq:gshape1} with a total transfer time of $T=20\, \Gamma^{-1}$.}
\label{figure1}
\end{figure}

For the following analysis, we consider a generic quantum network as illustrated in Fig.~\ref{figure1}(a), where two spatially separated nodes, labeled by the index $j=1,2$, are connected through a photonic waveguide or other bosonic quantum channel. Each node is represented by a single qubit with states $|0\rangle$ and $|1\rangle$ and to establish an efficient interface between the stationary qubits and the propagating photonic quantum states, the qubits are coupled to a local cavity mode via a JC interaction with a tunable coupling strength $g_j(t)$. Photons in the cavities decay into the waveguide (or are absorbed from the waveguide) with a fixed rate $\kappa$. This configuration provides the minimal amount of control for realizing a deterministic quantum-state-transfer protocol~\cite{Cirac:1997} and is representative of most quantum network implementations in the optical~\cite{Northup:2014,Ritter:2012,Reiserer:2015,Reiserer:2022,Schupp:2021} and in the microwave domains~\cite{Pechal:2014,Kurpiers:2018,Axline:2018,CampagneIbarcq2018,Zhong:2019,Magnard:2020,Almanakly:2025,Miyamura:2025}. To analyze realistic scenarios, we assume that during the quantum state transfer process both qubits are affected by random drifts of their transition frequencies, and in our model we include additional local driving fields to counteract this noise through dynamical decoupling strategies.

\subsection{Quantum network master equation}
To investigate quantum-state-transfer processes under the conditions described above, we consider, for simplicity, a purely unidirectional emission to the waveguide and describe the whole network by a cascaded master equation of the form~\cite{GardinerBook, Gardiner:1993,Carmichael:1993,ZollerBook} $(\hbar =1)$
\begin{align}\label{eq:bareME}
\dot{\rho}&=-i\sum_{j=1}^{2} \,[H_j(t),\rho]+ 
 \mathcal{D}_{\rm casc}[\sqrt{\kappa} a_{1}, \sqrt{\kappa}a_2]\rho.  
\end{align}
Here, $\rho$ is the density operator for the qubits and the cavity modes in both nodes. The nodes evolve under the local Hamiltonian
\begin{equation}\label{eq:noisyJC}
\begin{split}
H_j(t) = \, & \omega_{\rm c} a_j^\dag a_j + \frac{1}{2}\left[\omega_{\rm q} +\xi_j(t)\right]\sigma_j^z \\
&+ g_j(t)\left(a_j^{\dagger}\sigma^{-}_{j}+a_j\sigma^{+}_{j}\right)+ H^j_{\Omega}(t),
\end{split}
\end{equation}
where $a_j$ ($a_j^\dag$) are the annihilation (creation) operators for the cavity modes with frequency $\omega_{\rm c}$ and the $\sigma_j^k$ are the usual Pauli operators for the qubits with bare transition frequencies $\omega_{\rm q}$. In Eq.~\eqref{eq:noisyJC}, the $\xi_j(t)$ account for independent, random fluctuations of qubit frequencies and $H^j_\Omega(t)$ describes the driving of the qubits by additional external fields, as specified below.  

Photons in the first cavity decay into the waveguide with rate $\kappa$ and can subsequently be reabsorbed in the second cavity. This process is modelled by the dissipator in Eq.~\eqref{eq:bareME}, which, for the considered cascaded network configuration, is defined as 
\begin{equation}
\mathcal{D}_{\rm casc}[O_1,O_2]\rho  = \sum_{j=1,2} \mathcal{D}[O_j]\rho + [O_1\rho, O^{\dagger}_2]+[O_2,\rho O^{\dagger}_1].
\end{equation}
Here, the first contribution with $\mathcal{D}[O]\rho = O\rho O^{\dagger} -\{O^{\dagger}O,\rho\}_+/2$ accounts for the local decay of each individual cavity and the last two terms for the unidirectional, waveguide-mediated interaction.
Note that unidirectionality is convenient but not essential for realizing the quantum state transfer processes investigated below. Equivalent operations can be implemented between two nodes attached to a regular bidirectional channel~\cite{Korotkov:2011,Vogell:2017,Penas:2022}.

\subsection{Quantum state transfer}
Starting at time $t_0$ in an arbitrary qubit state $|\mathcal{Q}\rangle=\alpha |0\rangle + \beta |1\rangle$  in the first node, a basic task in a quantum network is to deterministically transfer this superposition to the second node at a final time $t_f$, that is,
\begin{equation}\label{eq:gshape1}
|\mathcal{Q}\rangle_1|0\rangle_2 \rightarrow |0\rangle_1|\mathcal{Q}\rangle_2.
\end{equation}
To quantify the success of this mapping, it is enough to consider a single representative superposition, for example, $|\mathcal{Q}\rangle= |+\rangle = (|0\rangle + |1\rangle)/\sqrt{2}$, and for the following discussion we define 
\begin{equation}
\mathcal{F}(t)= \langle +|\rho_2(t)|+\rangle,
\label{transfer_fid}
\end{equation}
where $\rho_2(t)$ is the reduced state of the second qubit,  as the fidelity of the quantum-state transfer at a given time $t\in[t_0,t_f]$. In the following analysis we restrict ourselves to symmetric time intervals with $t_0=-T/2$ and $t_f=T/2$, for a total duration $T=t_f-t_0$ of the transfer protocol.

In Ref.~\cite{Cirac:1997} and many follow-up works, it has been shown that for $\xi_j(t)=0$ and under otherwise ideal conditions, a state transfer can be implemented with arbitrarily high fidelity by identifying appropriate time-dependent pulses for the couplings $g_j(t)$, which permit a full emission and subsequent perfect reabsorption of the initial excited qubit state. Under the assumption that $\kappa \gg |g_j(t)|$ and $\omega_{\rm c}=\omega_{\rm q}$, a typical example of such control pulses is given by the symmetric choice  $g_2(t) = g_1(-t)$ and \cite{Cirac:1997,Stannigel:2011}
\begin{equation}\label{eq:gshape1}
g_1(t)= g
\begin{cases}
    \frac{e^{\Gamma t/2}}{\sqrt{2-e^{\Gamma t}}} \qquad {\rm for} \qquad -T/2 \le t < 0,\\
    \,\, 1  \qquad \qquad \,\,{\rm for}\qquad \quad    0 \le t\le T/2.
\end{cases}
\end{equation}
Here, $g$ is the maximal coupling strength and $\Gamma=4 g^2/\kappa$ denotes the corresponding maximal Purcell-enhanced decay rate of the excited qubit state. As shown in Fig.~\ref{figure1}(c), these pulses implement a 
state transfer with a residual transfer error 
\begin{equation}
    \mathcal{E}= 1- \mathcal{F}(t_f=T/2),
\end{equation}
which is exponentially suppressed as the total protocol time $T$ increases.   
In all numerical simulations below, we use equivalent optimal transfer pulses for arbitrary ratios of $g/\kappa$, which are specified in Appendix~\ref{app:pulses}.

\subsection{Noisy qubits}

In realistic implementations, the transition frequencies of the qubits can acquire random offsets or undergo slow drifts, which reduce the fidelity of the transfer process. While the microscopic origin and the precise details of these fluctuations depend on the experimental platform, 
we account for the impact of slow noise by modeling the frequency shifts $\xi_j(t)$ as two independent Ornstein--Uhlenbeck processes~\cite{Gillespie:1996} with zero mean and a two-point correlation function
\begin{equation}\label{eq:OU_Process}
\langle \xi_i(t)\xi_j(t')\rangle=\delta_{ij} \sigma^2 e^{-|t-t'|/\tau_c}.
\end{equation}
Here, $\tau_c$ denotes the correlation time of the noise and $\sigma$ characterizes its strength. In the quasistatic limit of interest, $\tau_c\rightarrow \infty$, the latter is related to the experimentally accessible pure dephasing time through $\sigma \approx \sqrt{2}/T_2^*$~\cite{Arrazola:2024}.

\begin{figure}
\centering
\includegraphics[width=\columnwidth]{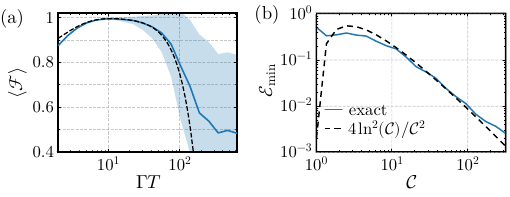}
\caption{(a) Average transfer fidelity $\langle \mathcal{F} \rangle\equiv \langle \mathcal{F}(T/2) \rangle $ as a function of the transfer time $T$ for $\kappa/g = 10$ and $T_2^* = 100/\Gamma$. The shaded region indicates the range of fluctuations ($\pm 1$ standard deviation).
(b) Minimum transfer error as a function of the cooperativity $\mathcal{C}$ for $\kappa/g = 10$, $T_2^* = \mathcal{C}/\Gamma$. The plot compares the exact numerically simulated error obtained for the approximate optimal time $T= 4\ln \mathcal{C}/\Gamma$ (solid line) with the scaling predicted in Eq.~\ref{eq:EminZSTN} (dashed line).}\label{figure2N}
\end{figure}

To illustrate the effect of low-frequency noise on the quantum-state-transfer protocol, Fig.~\ref{figure1}(b) shows the excited-state populations of the two qubits, defined as $P_j(t)={\rm Tr}\{|1\rangle_j\langle1|\rho(t)\}$. The results are shown both in the absence of noise (blue and orange solid curves) and averaged over 500 independent realizations of static frequency fluctuations, corresponding to $T_2^*=10/\Gamma$ and $\tau_c\rightarrow\infty$ (dark blue and red dashed curves). While the emission process at the sender node is hardly affected by the noise, it reduces the reabsorption probability at the receiving node. This reduction can be attributed to a small deviation from the exact dark-state condition~\cite{Cirac:1997} that underlies the reabsorption and is sensitive to the relative phase between the emitted photon and the receiving dipole. However, more significant is the noise-induced reduction of the state transfer fidelity, which is plotted in Fig.~\ref{figure1}(c) under the same conditions. 
Since the fidelity is sensitive to dephasing of both qubits, it is much more strongly affected by the noise and also continues to decrease during the final stage of the protocol, where the population transfer is already almost completed.

\subsection{Transfer errors in the presence of noise}

To analyze the impact of noise in more detail, we plot in Fig.~\ref{figure2N}(a) (blue solid curve) the noise-averaged state-transfer fidelity $\langle\mathcal{F}\rangle$ as a function of the transfer time $T$, for $\kappa/g=10$ and a dephasing time $T_2^*=100/\Gamma$. The plot exhibits a broad maximum, around which the residual transfer error is well approximated by the analytical estimate
\begin{equation}\label{eq:Error_undrivenN}
    \langle \mathcal{E}\rangle
\approx
\frac{1}{4}e^{-\Gamma T/2}
+
\left(\frac{T}{2T_2^*}\right)^2,
\end{equation}
which is shown as the black dashed line in Fig.~\ref{figure2N}(a). 
Here, the first term arises from an incomplete transfer when the protocol time $T$ is too short. For larger $T$, the error is dominated by the second term in Eq.~\eqref{eq:Error_undrivenN}, which accounts for the impact of dephasing. 
An optimal transfer fidelity is thus reached at a transfer time 
\begin{equation}
T^{\rm opt}
=
\frac{2}{\Gamma}
W\!\left(
\frac{\mathcal{C}^2}{8}
\right), \label{optm_timee}
\end{equation}
where $\mathcal{C}=\Gamma T_2^*$ is the cooperativity and $W$ is the Lambert $W$ function. For large cooperativities, $\mathcal{C}\gg1$, where 
$W(\mathcal{C}^2/8)\approx 2\ln(\mathcal{C})$, the minimal transfer error is well approximated by
\begin{equation}\label{eq:EminZSTN}
  \mathcal{E}_{\rm min}\approx 4\frac{\ln^2(\mathcal{C})}{\mathcal{C}^2}.
\end{equation}
In Fig.~\ref{figure2N}(b), we plot the transfer error as a function of the cooperativity $\mathcal{C}$ for $\kappa/g = 10$, $T_2^* = \mathcal{C}/\Gamma$, and a transfer time $T = 4\ln \mathcal{C}/\Gamma \approx T^{\rm opt}$. For sufficiently large cooperativities, where the approximations assumed in Eq.~\eqref{eq:EminZSTN} are valid, the error indeed follows this scaling prediction. From this estimate, we conclude that high-fidelity state transfer is attainable only in the regime of large cooperativity, $\mathcal{C} \gg 1$, a condition that is difficult to achieve in many experiments. Interestingly, however, once this condition is met, the effect of low-frequency noise in quantum state transfer protocols is efficiently suppressed. This is in contrast to imperfections stemming, for example, from unwanted qubit losses with rate $\gamma$, where a much weaker dependence $\mathcal{E}_{\rm min} \sim 1/\mathcal{C}_\gamma$ on the corresponding cooperativity $\mathcal{C}_\gamma=4g^2/(\kappa \gamma)$ is found~\cite{Gorshkov:2007}. A detailed derivation of the analytical estimates presented in this section is provided in Appendix~\ref{app:ideal_transfer_error}.

\subsection{Dynamical decoupling strategies for quantum state transfer protocols}
For idle qubits, it is well known that the detrimental effect of low-frequency noise can be efficiently suppressed with the help of DD techniques. The general idea behind such techniques is to flip the state of the qubit periodically, such that quasistatic frequency shifts affect both basis states equally and cancel out on average. This effect can be achieved using either pulsed or continuous driving fields. During the transfer protocol, however, the qubits decay into the waveguide and a naive implementation of such DD schemes is no longer possible. In addition, the ability to precisely control the shape of the emitted photonic wavepacket must be retained to obtain transfer fidelities sufficiently close to unity. 

In the following, we introduce and analyze two DD strategies that are compatible with these conditions in different parameter regimes: In the CDD scheme, each qubit is subjected to a constant resonant drive, which creates dressed states that are insensitive to quasistatic noise. This approach is most effective in the strong-driving regime, where the drive amplitude exceeds the cavity decay rate. In the PDD scheme, the qubit state is periodically inverted by a sequence of fast $\pi$-pulses, which refocuses the accumulated dephasing. PDD is effective over a wider range of parameters and is particularly useful for weak driving, where CDD cannot be employed and high-power drives are experimentally demanding. 
%We discuss both schemes in turn, starting with CDD.

\section{Continuous Dynamical Decoupling} \label{sec:CDD} 

We first consider a CDD strategy, where the qubits are driven continuously by a field of frequency $\omega_{\rm d}$ and fixed amplitude, i.e., 
\begin{equation}
H^j_{\Omega}(t)= \Omega \cos(\omega_{\rm d} t) \sigma_j^x. 
\end{equation}
Specifically, here we focus on resonantly driven qubits, $\omega_{\rm d}=\omega_{\rm q}$, where dynamical protection is optimal. After moving into a frame rotating with respect to $\omega_{\rm q}$ and applying the usual rotating-wave approximation (RWA),  the Hamiltonian of each node can be expressed as
\begin{equation}\label{eq:Hj_CDD}
 H_j(t) = \frac{\xi_j(t)}{2}\sigma_j^z + \frac{\Omega}{2}\sigma_j^x + \Delta_{\rm c}a_j^\dagger a_j + g_j(t)\left(\sigma_j^- a_j^\dagger + \sigma_j^+a_j\right),
\end{equation}
where $\Delta_{\rm c}=\omega_{\rm c}-\omega_{\rm d}$ is the detuning of the cavity from the drive. At this stage, it is convenient to change to a rotated qubit basis given by the dressed states 
\begin{equation}
|\tilde 0\rangle = \frac{|0\rangle - |1\rangle}{\sqrt{2}}, \qquad |\tilde 1\rangle = \frac{|0\rangle + |1\rangle}{\sqrt{2}}.
\end{equation} 
These states diagonalize the drive Hamiltonian, $\frac{\Omega}{2}\sigma_j^x= \frac{\Omega}{2}\tilde \sigma_j^z$, where the $\tilde \sigma_j^k$ denote the Pauli operators in the dressed basis. In this basis, and moving into an interaction picture with respect to $\tilde H_0=\sum_j (\Omega \tilde \sigma_j^z /2+\Delta_{\rm c} a_j^\dagger a_j)$, the Hamiltonian for a single node reads
\begin{equation}\label{eq:CDD_full_intN}
\begin{split}
 \tilde H_j(t)  = \, & -\frac{\xi_j(t)}{2}\left(\tilde{\sigma}_j^+e^{i\Omega t}  + \tilde{\sigma}_j^-e^{-i\Omega t} \right)\\
  &+ \frac{g_j(t)}{2}\left(\tilde \Sigma_j(t)  a_j^\dagger e^{i\Delta_{\rm c} t} +{\rm H.c.}\right),
\end{split}
\end{equation}
where
\begin{equation}
\tilde \Sigma_j(t)=\tilde \sigma_j^z -\tilde \sigma_j^+ e^{i\Omega t} + \tilde \sigma_j^- e^{-i\Omega t}
\end{equation} 
is proportional to the original qubit lowering operator, expressed in terms of dressed states. Note that the dissipative contributions in the master equation in Eq.~\eqref{eq:bareME} involve only cavity operators and are not affected by any of these transformations. 

\subsection{Protected state transfer}

\begin{figure}
\includegraphics[width=\columnwidth]{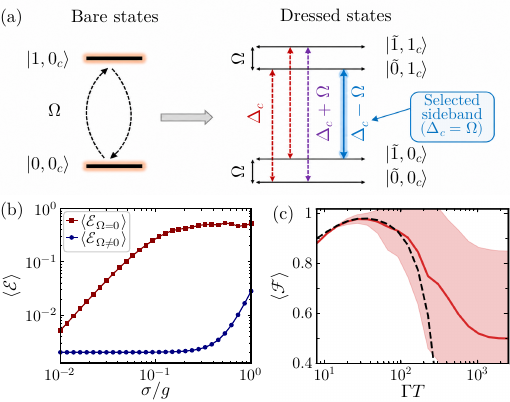}
\caption{\label{figure3N}
(a) Energy-level schematic of a driven JC model showing the bare and dressed states together with the corresponding sideband transitions. 
(b) Final transfer error $ \langle \mathcal{E}\rangle$ as a function of the static-noise strength $\sigma/g$ for the driven and undriven protocols with $\kappa/g = 2$ and $T=40/\Gamma$. For the driven protocol, the applied drive strength is $\Omega/g = 40$. (c) Average transfer fidelity (solid line) as a function of transfer time $T$ for 
$\kappa = 10 g$, $\Omega = 100 g$, and dephasing time $T_2^* = 1/\Gamma$. The black dashed line indicates analytical estimate given in Eq.~\eqref{eq:Error_CDD} and the shaded region the range of fluctuations ($\pm 1$ standard deviation). The simulations are averaged over 100 realizations of
quasistatic noise in both driven and undriven cases.}
\end{figure}

From the first line in Eq.~\eqref{eq:CDD_full_intN} we already see the basic mechanism behind CDD, namely that the noise is modulated by the fast Rabi frequency and its effect cancels out on average when $\xi_j(t)$ is varying sufficiently slowly. At the same time, however, the driving field also modulates the qubit-cavity coupling and induces three types of interactions [see Fig.~\ref{figure3N}(a)]. To implement a state transfer, we focus on the limit of strong driving, $\Omega \gg \kappa, \sigma, g$, and assume that the cavity modes are in resonance with the dressed states, $\Delta_{\rm c}\simeq \Omega$. Under these conditions, we can make another RWA and neglect, to a first approximation, all couplings that oscillate with $\Omega$. We obtain 
\begin{equation}\label{eq:CDD_JC_int}
 \tilde H_j(t) \simeq \frac{g_j(t)}{2}\left( \tilde \sigma_j^- a_j^\dagger+ \tilde \sigma_j^+ a_j \right),
\end{equation}
which corresponds to the same qubit–cavity interaction term employed in the original protocol, but with the coupling strength reduced by a factor of two. At the same time, the contribution from quasistatic noise has been eliminated. Therefore, within the validity of this strong-driving approximation, we expect that a successful state transfer can be achieved by an overall rescaling of the control pulses.

To verify this intuition,  we simulate a quantum state transfer protocol under CDD. For this example, we assume strong driving conditions, $\Omega/g=40$ and $\kappa/g=2$ to fulfill the RWA. Note that for these parameters, the cavity modes cannot be adiabatically eliminated and for the numerical simulations we use the corresponding transfer pulses discussed in Appendix~\ref{app:pulses}.  In Fig.~\ref{figure3N}(b), we plot the resulting state transfer error as a function of the noise strength $\sigma/g$ and compare it to the corresponding result without CDD. Note that in the driven case, the fidelity is defined for the transfer of a dressed superposition state $|\tilde +\rangle= (|\tilde 0\rangle + |\tilde 1\rangle)/\sqrt{2}$.  This numerical example shows the drastic impact of the decoupling scheme, which enables high-fidelity transfer operations, even when the noise strength becomes comparable to the maximal coupling $g$. Specifically, for $\sigma\approx g$ we still observe an approximately 20-fold reduction in the transfer error compared to the undriven case, and transfer fidelities above $97\%$.

\subsection{Error analysis}
To obtain a more systematic understanding of the benefits and limitations of the CDD approach, we now discuss in more detail the residual sources of errors, which arise (i) from the finite pulse duration as in the undriven case, (ii) from a residual, second-order contribution of the noise, and (iii) from an imperfect sideband resolution. The latter means that for any small but nonvanishing ratio $\kappa/\Omega$, all the other couplings in the second line in Eq.~\eqref{eq:CDD_full_intN}, which are not of JC-type, cannot be fully suppressed and spoil the transfer.  

In Appendix~\ref{app:CDD_error} we derive an effective master equation, which is valid under strong driving conditions, $\Omega\gg \kappa,g,\sigma$, but takes the lowest-order corrections from the three sources of imperfections into account. For simplicity, this master equation is only derived for the bad-cavity regime $\kappa\gg g$, where the dynamics of the photons can be eliminated. In the limit $\Omega/\kappa\gg1$ and omitting a deterministic Stark shift of the qubit frequencies,  the resulting equation of motion for the reduced state of the qubits, $\rho_{\rm q}$, can be written as 
\begin{equation}\label{eq:effective_ME_final1}
\begin{split}
\dot\rho_{\rm q}
={}&
-i[H^{(2)}_\xi(t),\rho_{\rm q}]
+
\mathcal D_{\rm casc}[C_1^-,-C_2^-]\rho_{\rm q} \\ 
&+
\mathcal D_{\rm casc}[C_1^z,C_2^z]\rho_{\rm q}
+
\mathcal D_{\rm casc}[C_1^+,C_2^+]\rho_{\rm q},
\end{split}
\end{equation}
where the first term represents the residual, second-order frequency shift from the noise  
\begin{equation}
H^{(2)}_\xi(t)
=\sum_{j=1}^{2}
\frac{\xi_j^2(t)}{4\Omega}
\tilde\sigma_j^z. 
\end{equation}
The remaining terms in Eq.~\eqref{eq:effective_ME_final1} represent the photon-mediated communication channels, where $C_j^-=\sqrt{\tilde\Gamma_j(t)} \tilde\sigma_j^-$ is the effective jump operator that arises from the resonant JC interaction in Eq.~\eqref{eq:CDD_JC_int} and is used to implement the state transfer, as discussed above. Here, $\tilde\Gamma_j(t)=g_j^2(t)/\kappa=\Gamma_j(t)/4$ are
the Purcell decay rates for the reduced couplings $g_j(t)/2$ that appear in Eq.~\eqref{eq:CDD_JC_int}. The other two channels with 
\begin{align}
C_j^z
&\simeq \sqrt{\tilde\Gamma_j(t)}
\frac{\kappa}{2\Omega}
\tilde\sigma_j^z,\qquad 
C_j^+\simeq
\sqrt{\tilde\Gamma_j(t)}
\frac{\kappa}{4\Omega}
\tilde\sigma_j^+,
\end{align}
arise from off-resonant interactions between the dressed states and the cavity modes. Compared to the main communication channel, their influence is suppressed by the factor $(\kappa/\Omega)^2$, but both contributions perturb the transfer process in any realistic setup where this ratio is finite.   

By evaluating the effect of the different imperfections on the quantum state transfer individually (see Appendix~\ref{app:CDD_error}), the total transfer error under CDD can be approximated as
\begin{equation}
 \langle \mathcal{E}\rangle
\simeq
\frac{1}{4}e^{-\Gamma T/8}
+\frac{T^2}{2\Omega^2 (T_2^*)^4}
+\eta_\kappa
\left(\frac{\kappa}{\Omega}\right)^2,
\label{eq:Error_CDD}
\end{equation}
where $\eta_\kappa\simeq 0.64 $ is a numerical constant. By introducing the enhanced cooperativity $\mathcal{C}_{\Omega}=(\Omega T_2^*)\mathcal{C}$~\cite{Arrazola:2024}, we can again identify an optimal transfer time, $T^{\rm opt}=8
W(\mathcal{C}_{\Omega}^2/256)/\Gamma$,
for which the minimum transfer error in the limit $\mathcal{C}_{\Omega}\gg1$ is
\begin{equation}
\mathcal{E}_{\min}
\approx
\left(\frac{ 8 \sqrt{2} \ln\mathcal{C}_{\Omega}}
{\mathcal{C}_{\Omega}}\right)^2
+
\eta_\kappa
\left(\frac{\kappa}{\Omega}\right)^2,
\label{eq:Emin_CDD_asymptotic}
\end{equation}
up to subleading logarithmic corrections.

\begin{figure}[t]
\includegraphics[width=\columnwidth]{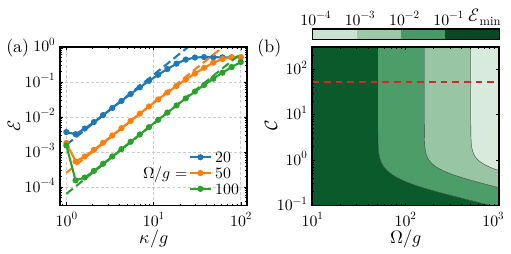}
\caption{\label{CDDfigure}
Performance of the CDD protocol. 
(a) Plot of the transfer error, $\mathcal{E} = 1 - \mathcal{F}(T/2)$, as a function of  
$\kappa/g$, in the absence of frequency noise, $\sigma=0$, and for a fixed transfer time $T= 80/\Gamma$. The dashed lines represent the analytic prediction $\mathcal{E}_\kappa = \eta_\kappa(\kappa/\Omega)^2$.
(b) The minimum transfer error, obtained by minimizing Eq.~\eqref{eq:Error_CDD} with respect to the transfer time $T$, is plotted as a function of $\Omega/g$ and the cooperativity $\mathcal{C}$ for a fixed ratio of $\kappa/g=20$. The red dashed line marks the value of $\mathcal{C}\approx 53$, below which the minimum transfer error of the unprotected protocol, obtained in the same way from Eq.~\eqref{eq:Error_undrivenN}, is above 1\%. In this regime, it is still possible to obtain arbitrarily low transfer errors for sufficiently large $\Omega$.}
\end{figure}

In Fig.~\ref{figure3N}(c) we plot the average transfer fidelity versus the transfer time $T$, for $\kappa=10 g$, $\Omega=100 g$, and dephasing time $T_2^*=1/\Gamma$.
As in the undriven case,
the fidelity is initially limited by the finite duration of the
state-transfer protocol. As the transfer time is increased,
this contribution is exponentially suppressed and the fidelity approaches its maximum value at $T\approx 40\Gamma^{-1}$. For longer transfer times, however, the accumulation of dephasing errors
eventually leads to a decrease of the transfer fidelity. The
analytical estimate in Eq.~\eqref{eq:Error_CDD} reproduces this competition and the resulting optimum very accurately.

Despite a strong suppression of dephasing noise, Fig.~\ref{figure3N}(b) already shows that the transfer error for the CDD protocol saturates at a finite value that is independent of the noise strength. In the bad-cavity regime, this limit is captured by the contribution $\mathcal{E}_\kappa = \eta_\kappa(\kappa/\Omega)^2$ associated with an imperfect sideband resolution. 
In Fig.~\ref{CDDfigure}(a), we address this residual transfer error more systematically and plot it in the absence of noise for varying $\kappa/g$ and for different values of $\Omega/g$. In this plot, the transfer time is fixed to $T= 80 /\Gamma$ such that the finite-transfer-time error, $e^{-\Gamma T/8}\lesssim 10^{-4}$, is negligible. The dashed lines represent the analytic prediction for $\mathcal{E}_\kappa$.

Finally, in Fig.~\ref{CDDfigure}(b), we plot the minimum transfer error, obtained by minimizing Eq.~\eqref{eq:Error_CDD} with respect to $T$, as a function of $\Omega/g$ and the bare cooperativity $\mathcal{C}$ for a fixed value of $\kappa/g=20$. The minimum error decreases with increasing $\Omega/g$, reflecting the suppression of residual dephasing and off-resonant dissipative processes. For $\mathcal{C}\gtrsim1$, the contours become nearly vertical, indicating that the error becomes largely independent of the cooperativity. In this regime, the error is dominated by the off-resonant dissipative contribution $\propto$ $(\kappa/\Omega)^2$, and further error suppression requires increasing $\Omega/\kappa$. For smaller cooperativities, $\mathcal{C}\lesssim1$, the contours bend toward larger $\Omega/g$, indicating that a stronger drive is required to achieve the same transfer error.

\section{Pulsed Dynamical decoupling}
The discussion of the CDD protocol in the previous section shows how quasistatic frequency fluctuations can be efficiently eliminated, while retaining a controllable qubit-photon interface. This approach relies, however, on the sideband resolution of the dressed states. In a given experiment, this condition may not be achievable, due to limits on available drive power, heating of the sample, or other constraints.  To overcome this limitation, we now discuss a PDD strategy, which is particularly suited for systems where $\kappa$ is the largest frequency scale. 

\begin{figure}[t]
\centering
\includegraphics[width=\columnwidth]{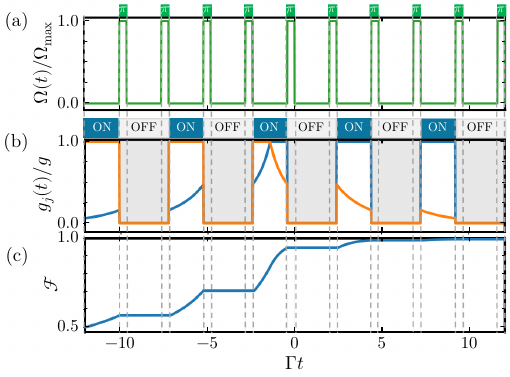}
\caption{\label{figure_PDD_NOISE_FREE}Illustration of a  quantum state transfer using the
    JC-Gap protocol. (a) Train of resonant $\pi$ pulses with normalized amplitude $\Omega(t)/\Omega_{\max}$, where $\Omega_{\max}=2g$ in this example.
    (b) Temporal evolution of the normalized qubit-cavity
    couplings $g_j(t)/g$ with ON-OFF sequence.
    The coupling envelopes follow the uninterrupted
    state-transfer protocol during the ON intervals
    and are switched off during the OFF intervals.
    Simultaneous $\pi$-pulses are applied to both qubits at the
    switching boundaries.
    (c) Plot of the state-transfer fidelity $\mathcal{F}(t)$ during the JC-Gap protocol. The fidelity increases
    predominantly during the ON intervals and
    remains approximately constant during the
    OFF intervals. The simulated protocol consists of
    $N=5$ segments and $\kappa/g=20$.}
\end{figure}

\subsection{Pulsed decoupling}
In the following, we consider a scenario where each of the qubits is driven by a train of fast, resonant $\pi$-pulses as shown in Fig.~\ref{figure_PDD_NOISE_FREE}(a). In a frame rotating with $\omega_{\rm d}=\omega_{\rm q}$, the resulting drive Hamiltonian reads 
\begin{equation}
H^j_{\Omega}(t)=  \frac{\Omega_j(t)}{2
}\sigma_j^x,
\end{equation}
where the pulse envelopes are composed of a series of idealized rectangular pulses, 
\begin{equation}\label{eq:OmegaPulses}
\Omega_{j}(t)= \sum_{n=1}^{N_\pi} \pi \Theta_n(t-t_{j,n}).
\end{equation}
Here, the $t_{j,n}$ denote the times at which the individual $\pi$-pulses are applied to the $j$-th qubit and the window function assumes a value of $\Theta_n(t)=1/\tau_\pi$ for $t\in[-\tau_\pi,0]$ when $n$ is odd and  $t\in[0,\tau_\pi]$ when $n$ is even, and $\Theta_n(t)=0$ otherwise. The duration of each pulse, $\tau_\pi$, is determined by the maximal driving strength that can be applied in a given experiment. However, since the $\pi$-pulses can be implemented during times where $g_j(t)=0$, the precise duration of the pulses does not influence the proposed protocols significantly. Therefore, we assume $\tau_\pi\rightarrow 0$ for now. We also neglect any propagation delays between the nodes and assume that all $N_\pi$ pulses are applied synchronously, i.e., $t_{1,n}=t_{2,n}=t_n$.  

To describe the evolution of the qubit system under the influence of DD pulses, it is convenient to change into a so-called toggling frame~\cite{Arrazola:2025} via the unitary transformation
\begin{equation}
U_\pi(t)=e^{-i \int_{t_0}^t ds H_{\Omega}(s)}=
\begin{cases}
\mathbbm{1}, & t\in \mathcal{T}_o\\
X_1\otimes X_2, & t\in \mathcal{T}_e
\end{cases}.
\end{equation}
Here, $H_\Omega(t)=\sum_j H_{\Omega}^j(t)$, $X_j= e^{-i \sigma_j^x\pi/2}$ and $\mathcal{T}_o$ ($\mathcal{T}_e$) refers to the 
union of all odd (even) time intervals between the $\pi$-pulses.  %$\tilde{O}(t) = U_{\pi}^{\dagger}(t)\, O\, U_{\pi}(t)$
In this toggling frame, the noise Hamiltonian reads
\begin{equation}
\tilde H_{\xi}(t)= U_{\pi}^{\dagger}(t) H_{\xi}(t)U_{\pi}(t) =  \sum_j  f(t) \frac{\xi_j(t)}{2} \sigma_j^z,
\end{equation}
where the toggling function $f(t)=\pm 1$ flips its sign after each $\pi$-pulse and $f(t)=f(-T/2)=1$ after an even number of pulses. Therefore, for idle qubits and equally spaced pulses, the effect of any static noise is exactly canceled. These pulses, however, also disrupt the coupling to the cavity modes and in the toggling frame the original JC interaction between qubit and photons in the $j$-th node reads
\begin{equation}
\begin{split}
\tilde{H}^j_{\rm JC}(t) = {}& 
\frac{g_j(t)}{2}\left[1+f(t)\right](\sigma_j^- a_j^\dagger + \sigma_j^+a_j)\\
&+\frac{g_j(t)}{2}\left[1-f(t)\right](\sigma_j^+ a_j^\dagger + \sigma_j^-a_j).
\end{split}\label{JC-GAP-prot}
\end{equation}
This means that in each node, the system alternates periodically between a JC-type and an anti-JC-type coupling. 

\subsection{JC-Gap protocol}

To make PDD compatible with the quantum state-transfer protocol, we assume that the qubit-cavity couplings $g_j(t)$ are only switched on during intervals in which the toggling-frame interaction $\tilde{H}_{\rm JC}(t)$ in Eq.~\eqref{JC-GAP-prot} is of JC type~\cite{Beaudoin:2017,Groszkowski:2022}. We then divide the total transfer interval $[-T/2,T/2]$ into $N=N_{\pi}/2$ segments of duration $\tau=T/N$. In each segment, we apply the sequence ON--$\pi$--OFF--$\pi$, as shown in Fig.~\ref{figure_PDD_NOISE_FREE}. During the ON intervals, the time-dependent couplings $g_j(t)$ are chosen such that when those intervals are grouped together, the $g_j(t)$ reproduce the coupling profiles of the ideal uninterrupted protocol specified in Eq.~\eqref{eq:gshape1}. During the OFF intervals, $g_j(t)=0$ and the qubits are decoupled from the cavity modes. 

By choosing the ON and OFF intervals in this sequence to be of equal duration, the quasistatic noise will be canceled on average after each segment. Note that according to our specification of the pulses below Eq.~\eqref{eq:OmegaPulses}, the $\pi$ pulses are applied just before and right after the OFF intervals, and during this time the qubits are still decoupled from the cavity, as depicted in Fig.~\ref{figure_PDD_NOISE_FREE}(b).  Therefore, apart from extending the time of each segment by $ 2\tau_\pi$, a finite pulse time has no influence on this protocol, as long as $\tau_\pi \sigma\ll1$ still holds.

In the bad-cavity regime, $\kappa\gg g$, the cavity response time is short compared to the timescale of the qubit dynamics, and the photon population in each cavity follows the couplings $g_j(t)$ instantaneously. % $(g/\kappa)^2$. 
Therefore, switching off the qubit--cavity couplings effectively pauses the transfer, which is then resumed during the next ON interval. As shown in Fig.~\ref{figure_PDD_NOISE_FREE}(c), in this limit the JC-Gap protocol can thus be employed to realize a perfect state transfer during the ON intervals, while the OFF intervals are used to refocus the noise.

\subsection{Error analysis}

Having established the JC-Gap protocol,  we now analyze the main contributions to the state-transfer error. As derived in Appendix~\ref{app:PDD_error}, the average transfer
error can be approximated as
\begin{equation}
\label{eq:JCgap_error}
\langle \mathcal E \rangle
\simeq
\frac{1}{4}e^{-\Gamma T/4}
+
\frac{1}{12}
\left(\frac{T}{NT_2^*}\right)^2
+
\frac{2N}{\kappa T}.
\end{equation}
Here, the three terms describe the
finite-transfer-time error, residual dephasing
due to quasistatic frequency fluctuations,
and population loss associated with the transient
cavity dynamics, respectively. Higher-order corrections due to the finite duration
of the $\pi$-pulses~\cite{Arrazola:2025} are neglected.

\begin{figure}[t]
\includegraphics[width=\columnwidth]{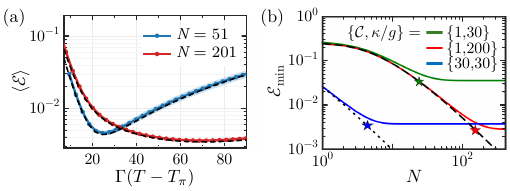}
\caption{\label{PDDfigure1} Performance of the PDD protocol.  (a) Transfer error $\langle \mathcal{E}\rangle$ as a function of the total  transfer time $T$ for $\kappa = 100g$, $\Omega = 5g$, $T_2^*=3/\Gamma$,  and $N = 51$ (blue) and $N = 201$ (red).  The black dashed lines indicate the analytical estimate given in Eq.~\eqref{eq:JCgap_error} and $T_\pi=2N\tau_\pi$. 
(b) Plot of the minimal transfer error as a function of the number of segments $N$, obtained by minimizing Eq.~\eqref{eq:JCgap_error} with respect to $T$ for each $N$ and for $\{\mathcal{C}, \kappa/g\} = \{1,30\}$ (green), $\{1,200\}$ (red), and $\{30,30\}$ (blue). The dashed and  dotted lines indicate the same quantity, but without including the switching error.}
\end{figure}

In Fig.~\ref{PDDfigure1}(a) we plot the transfer error as a function of the total protocol time for $\kappa/g=100$, $\mathcal C=3$ and $\Omega/g=5$. For this plot, we compare two pulse sequences with $N=51$ and $N=201$ segments, respectively. The dashed lines show the analytical estimate in Eq.~\eqref{eq:JCgap_error}, which agrees very well with the numerical results. For short protocol durations, the finite-transfer-time error dominates, whereas for sufficiently long durations, residual dephasing becomes dominant. We also see how increasing the number of $\pi$ pulses reduces the minimal achievable error.

For sufficiently small $N$, the switching error given by the last term in Eq.~\eqref{eq:JCgap_error}, which arises from a nonvanishing response time of the cavity, can be neglected. We can then introduce the enhanced cooperativity as $\mathcal{C}_{N}=N\mathcal{C}$, and use a similar analysis as above to obtain the optimal transfer time and minimal transfer error, 
\begin{equation}
T^{\mathrm{opt}}
\simeq \frac{8}{\Gamma}\ln\mathcal C_N
\end{equation}
and
\begin{equation}
\mathcal E^{(1)}_{\rm min}
\simeq
\frac{16}{3}
\frac{\ln^2\mathcal C_N}{\mathcal C_N^2}.
\end{equation}
This estimate predicts that the minimum error decreases with increasing $N$, consistent with the behavior observed in Fig.~\ref{PDDfigure1}(a). 

As $N$ increases, the switching error neglected above eventually becomes relevant. This error arises from the fact that after the qubit-cavity coupling is switched off, a residual cavity population of  $\langle a_j^\dag a_j\rangle\sim O(g^2/\kappa^2)$ is still left, which decays subsequently during the OFF interval without contributing to the transfer. As discussed in more detail in Appendix~\ref{app:PDD_error}, a similar correction also occurs when the coupling is switched back on. The associated error thus accumulates with each switching event.   

By treating $N$ as a continuous variable, we obtain the following optimal number of segments 
\begin{equation}
N^{\mathrm{opt}}
=
T\left[\frac{\kappa}{12(T_2^*)^2}\right]^{1/3},
\end{equation}
for which the transfer error in Eq.~\eqref{eq:JCgap_error} reaches a minimal value of 
\begin{equation}\label{eq:E2minbound}
\mathcal E^{(2)}_{\rm{min}}
\simeq
\frac14 e^{-\Gamma T/4}
+
\left(\frac{3}{2\kappa T_2^*}\right)^{2/3} \geq  \left(\frac{6g^2}{\kappa^2\mathcal C}\right)^{2/3}.
\end{equation}
This establishes an error floor for the PDD protocol that cannot be lowered by further increasing $N$, in contrast to the continued improvement predicted by $\mathcal E^{(1)}_{\rm min}$ when switching loss is neglected. Interestingly, this limit is independent of the coupling strength $g$ and depends on the product $\kappa T_2^*$ only.

In Fig.~\ref{PDDfigure1}(b), we plot the minimum of Eq.~\eqref{eq:JCgap_error} with respect to the transfer time $T$ as a function of $N$. For
$\mathcal C=1$ and $\mathcal C=30$, the dashed and dotted lines represent
the same minimum in the absence of the switching error. The stars indicate the number of segments $N^*$ beyond which the error is limited by the bound $\mathcal E_{\min}^{(2)}$ in Eq.~\eqref{eq:E2minbound}.  The results illustrate the transition
from the dephasing-limited regime to the switching-loss-limited regime, where the minimum error approaches a value that is independent of the number of $\pi$-pulses. Note that switching the couplings on and off adiabatically reduces the switching error by about a factor of two, but does not qualitatively change the conclusions above.

\subsection{JC-anti-JC protocol}
In our analysis so far we have considered a JC-type interaction between the qubits and the cavity modes with a tunable coupling. In practice, such a tunable coupling can be realized with the help of a Raman process via an intermediate excited state~\cite{Cirac:1997}. By switching the resonance conditions of this Raman process or by involving additional intermediate states, the same techniques can be used to engineer an additional anti-JC coupling of the form (see, for example, Ref.~\cite{Dimer:2007})
\begin{equation}
H_{\rm AJC}(t) =\sum_j g^\prime_j(t)\left(\sigma_j^-a_j+\sigma_j^+a_j^\dagger\right),
\end{equation}
which can be added to our initial model in Eq.~\eqref{eq:bareME}. Then, by alternately switching on the JC coupling $g_j(t)$ during the ON intervals and the anti-JC couplings  $g^\prime_j(t)$ during the OFF intervals, the resulting combined interaction in the toggling frame, $\tilde H_{\rm JC}(t)+\tilde H_{\rm AJC}(t)$, realizes a continuous qubit-cavity coupling that is identical to the original, uninterrupted JC coupling. 

In systems where such engineering capabilities are available, this JC–anti-JC scheme can overcome the fundamental limitation of the JC-Gap protocol analyzed above. Since the qubit-cavity coupling is always on, errors associated with transient cavity dynamics are eliminated, and the overall protocol duration is reduced by a factor of two. At the same time, the qubit states are still periodically flipped, allowing the effects of quasistatic noise to be systematically suppressed by increasing the number of decoupling pulses. Note, however, that implementing this PDD scheme requires $\pi$ pulses that are short compared to $1/\kappa$. The limiting transfer error therefore depends on implementation-specific details, such as the speed and fidelity of these pulses, rather than being fundamentally constrained by the parameters of the qubit–photon interface itself.

\section{Discussion and Conclusions}
In summary, we have investigated the detrimental effects of quasistatic frequency fluctuations on cavity-mediated quantum state transfer protocols between two nodes in a quantum network. To overcome this problem, we have presented and analyzed two complementary DD strategies using continuous and pulsed driving fields, respectively.  We have shown that by driving the qubits continuously, one can establish an effective JC interaction between the cavity modes and the dressed qubit states, which are first-order insensitive to noise. In this case, a quantum state transfer can be realized using the same pulse shapes as in the original proposals, albeit with a reduced rate. In contrast to the CDD scheme, which requires sideband resolution and thus  rather strong driving fields, the PDD strategy avoids this requirement and can be used to realize a protected state transfer with moderate driving fields. The key idea behind this scheme is to divide the whole protocol into alternating ON segments, where the transfer is taking place, and OFF segments, where the qubits are idle and the noise is refocused. This scheme introduces additional errors associated with this repeated interruption of the qubit-cavity interactions and is thus particularly effective in the bad-cavity regime, where $\kappa$ is the dominant frequency scale and switching-induced losses are suppressed.   

\begin{figure}[t]
\includegraphics[width=\columnwidth]{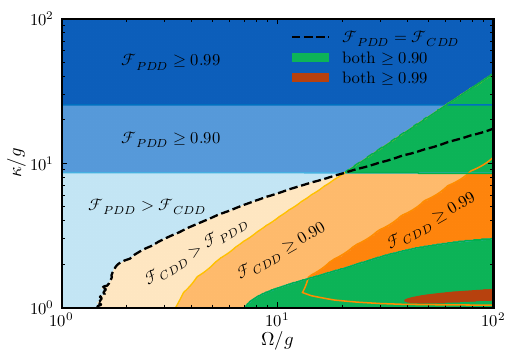}
\caption{\label{Phase_diagram} Comparison of PDD and CDD protocols. The plot shows the average state-transfer fidelity as a function of $\kappa/g$ and $\Omega/g$ for $T_2^* = 40/\Gamma$ and $T=40/\Gamma+T_\pi$. Here, $T_\pi=0$ for the CDD scheme and $T_\pi=2N\tau_\pi=2N\pi/\Omega$ for PDD, assuming a fixed number of $N=30$ segments. The blue regions indicate parameter regimes where PDD performs better than CDD, while the orange regions indicate regimes where CDD performs better than PDD. Dark and light shades correspond to fidelities above $99\%$ and $90\%$, respectively, whereas the palest shades correspond to fidelities below $90\%$ but still higher than those of the competing protocol. The green regions indicate parameter regimes where both protocols achieve fidelities above $90\%$, and the red region where both exceed $99\%$. The black dashed curve marks the crossover boundary ($\mathcal{F}_{\rm PDD} = \mathcal{F}_{\rm CDD}$).}
\end{figure}

For both schemes, we performed exact numerical simulations of the transfer protocol and derived accurate analytical estimates for the residual transfer errors, which can be used to assess the suitability of the CDD and PDD strategies for a given experimental setup. As an example, in Fig.~\ref{Phase_diagram}, we compare the performance of both schemes as a function of the cavity decay rate $\kappa$ and the maximum available driving strength $\Omega$. Consistent with our analytical predictions, we find that the performance of the PDD scheme is essentially independent of the available driving strength and improves with increasing cavity decay rate. In contrast, the CDD scheme requires a minimum driving strength to become effective, as determined by the sideband resolution of the dressed states. As a result, there are regions of parameter space in which either CDD or PDD performs better, as well as regimes in which both approaches achieve very high state-transfer fidelities.

A noteworthy feature in this plot is the region $\kappa\sim g$ and $\Omega\gg \kappa$, where despite the slow cavity decay rate, the PDD scheme performs exceptionally well. In this regime, which was not covered in our analysis above, the pulses are applied on a timescale much faster than the photon lifetime and the qubit-cavity coupling can be effectively replaced by a time-averaged coupling of half the strength. In other words, the individual pulses are no longer resolved by the cavity dynamics and there is no longer a clear distinction between the CDD and PDD schemes.  Note, however, that this comparison was performed for a fixed noise strength and a fixed number of decoupling pulses, and that the precise locations of the boundaries between these regimes depend on these parameters.

Overall, the pulsed and continuous decoupling schemes introduced in this work provide two complementary control strategies that together enable noise-protected quantum state transfer across a broad range of quantum network implementations. For a given experimental setup, these basic strategies can be further refined, for example, by optimizing the pulse sequences, tailoring the driving fields to the relevant noise spectrum, or combining elements of both approaches. Our results thus extend the established DD toolbox for stationary qubits to larger network architectures, where similar techniques can then be used to protect not only quantum memories but also the conversion and transfer of quantum information.

\section{acknowledgment}
We thank Andreas Reiserer and Joan Agusti for valuable feedback and discussions and acknowledge support from the Deutsche Forschungsgemeinschaft (German Research Foundation), Project No. 522216022, the Basque Government through Project No. IT1887-26, and the Swiss National Science Foundation through Project No. CRSII 222812/1. This research is part of the Munich Quantum Valley, which is supported by the Bavarian state government with funds from the Hightech Agenda Bayern Plus.

\appendix
\section{Transfer pulses}
\label{app:pulses}
For completeness, in this Appendix we briefly outline the derivation of the state-transfer pulses $g_j(t)$, following the original analysis of Ref.~\cite{Cirac:1997}. As a starting point, we note that on resonance, $\omega_{\rm q}=\omega_{\rm c}$, and after moving into a rotating frame with respect to that common frequency, the master equation in Eq.~\eqref{eq:bareME} can be rewritten, for $\Omega_j(t)=\xi_j(t)=0$, as  
\begin{equation}\label{eq:ME_cascaded}
\dot \rho= - i \left(H_{\rm nh}\rho-\rho H_{\rm nh}^\dag\right) + J\rho J^\dag, 
\end{equation}
with a collective jump operator $J=\sqrt{\kappa}(a_1+a_2)$ and a non-Hermitian Hamiltonian
\begin{equation}\label{eq:A1}
\begin{split}
H_{\rm nh}(t)
=\, &\sum_{j=1}^{2}g_j(t)\left(\sigma_j^+a_j+\sigma_j^-a_j^\dagger\right) \\
&-i\frac{\kappa}{2}
\left(
a_1^\dagger a_1+a_2^\dagger a_2+2a_2^\dagger a_1
\right).
\end{split}
\end{equation}
In a perfect state transfer, no photon is lost. Equivalently, the dark-state condition $J|\Psi(t)\rangle=~0$ is fulfilled for all $t\in[-T/2,T/2]$. Under this constraint and starting from a pure initial state, it is enough to study the evolution of the wavefunction $|\Psi(t)\rangle$ under the action of $H_{\rm nh}$~\cite{Cirac:1997}. 

Since the JC interaction conserves the total number of qubit and photonic excitations, we consider the ansatz 
\begin{align}
|\Psi(t)\rangle
&=
\alpha_1(t)|1,0\rangle_{\rm q}|0,0\rangle_{\rm c}
+\alpha_2(t)|0,1\rangle_{\rm q}|0,0\rangle_{\rm c}
\nonumber\\
&\quad
+i \beta_1(t)|0,0\rangle_{\rm q}|1,0\rangle_{\rm c}
+i \beta_2(t)|0,0\rangle_{\rm q}|0,1\rangle_{\rm c}\\
&\quad
+\gamma(t)|0,0\rangle_{\rm q}|0,0\rangle_{\rm c}, \nonumber
\label{eq:AppA_Ansatz}
\end{align}
where the $\alpha_j$ ($\beta_j$) represent the excited qubit (photonic) components. For the derivation of the transfer pulses we can set $\gamma(t)=0$ without loss of generality and assume the normalization condition $1=\sum_j \left(|\alpha_j(t)|^2+|\beta_j(t)|^2\right)$. 

To impose the dark-state condition from above, we define the symmetric and anti-symmetric amplitudes $\beta_{s,a}=(\beta_{1}\pm \beta_{2})/\sqrt{2}$ and set $\beta_{s}(t)=\dot \beta_s=0$. From this condition and the other equations of motion  we obtain  
\begin{equation}
g_2(t)=
-\frac{\sqrt{2}\kappa\,\beta_a(t)+2g_1(t)\alpha_1(t)}
{2\alpha_2(t)},
\label{eq:A3}
\end{equation}
together with
\begin{align}
\dot{\alpha}_1(t)&=\frac{g_1(t)\beta_a(t)}{\sqrt{2}}, \label{eq:d1dot} \\
\dot{\beta}_a(t)&=-\frac{\kappa}{2}\beta_a(t)-\sqrt{2}g_1(t)\alpha_1(t).
\label{eq:betaadot}
\end{align}
The remaining amplitude follows from the normalization, $
|\alpha_2(t)|^2=1-|\alpha_1(t)|^2-|\beta_a(t)|^2$. By solving these equations for a given function $g_1(t)$ for $t\geq 0$, we can derive the corresponding transfer pulse $g_2(t)$ for positive times. The control pulses for $t<0$ follow from the assumption of time-symmetric pulses, $g_2(t)=g_1(-t)$.

A simple set of transfer pulses can be derived from the ansatz $g_1(t)=g$ for $t\geq0$. Under this assumption, we can integrate Eq.~\eqref{eq:d1dot} and Eq.~\eqref{eq:betaadot} with initial conditions 
$\alpha_{1}(0)=\sqrt{\kappa^{2}/[2(\kappa^{2}+4g^{2})]} $  and $
\beta_{a}(0)=-\sqrt{1-2\alpha_{1}^{2}(0)}$. These values follow from $g_1(0)=g_2(0)=g$ and $\alpha_1(0)=\alpha_2(0)$ for symmetric pulses. The resulting formal solutions can be written as,
\begin{equation}
\alpha_1(t)=e^{-\kappa t/4}X(t),
\qquad
\beta_a(t)=e^{-\kappa t/4}Y(t),
\label{eq:A5}
\end{equation}
and
\begin{equation}
g_2(t)=
-\frac{
e^{-\kappa t/4}
\left[
\sqrt{2}\kappa Y(t)+2g X(t)
\right]
}
{
2\sqrt{
1-e^{-\kappa t/2}
\left(
|X(t)|^2+|Y(t)|^2
\right)
}
}.
\label{eq:g2_general}
\end{equation}
Here,
\begin{align}
X(t)&=
\alpha_1(0)\cosh\left(\frac{\lambda t}{2}\right) \nonumber \\
&+
\frac{
\sqrt{2}\beta_a(0)g+\frac{\kappa}{2}\alpha_1(0)
}
{\lambda}
\sinh\left(\frac{\lambda t}{2}\right),\\
Y(t)&=
\beta_a(0)\cosh\left(\frac{\lambda t}{2}\right)\nonumber \\
&-
\frac{
2\sqrt{2}\alpha_1(0)g+\frac{\kappa}{2}\beta_a(0)
}
{\lambda}
\sinh\left(\frac{\lambda t}{2}\right),
\end{align} 
and $\lambda=\sqrt{\kappa^2/4-4g^2}$. 

\begin{figure}[t]
\includegraphics[width=\columnwidth]{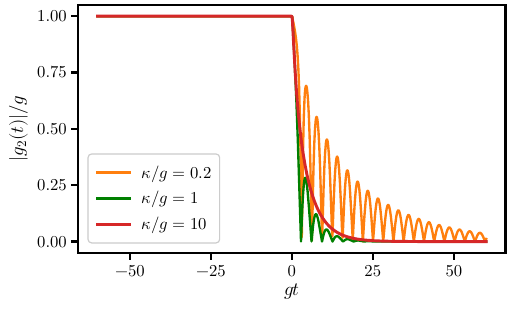}
\caption{\label{Pulses} Shape of the transfer pulse $g_2(t)$ given in Eq.~\eqref{eq:g2_general} for three  different ratios $\kappa/g$.}\label{Pulses_shapes}
\end{figure}

Depending on the ratio $\kappa/g$ the rate $\lambda$ is either real or imaginary, resulting in overdamped or underdamped oscillatory solutions for $g_2(t)$, as illustrated in Fig.~\ref{Pulses}. Since the transfer time is limited by the cavity decay rate, it is usually sufficient to consider the regime $g\lesssim \kappa$. In the limit $g\ll \kappa$, we can approximate $\beta_a(t)\simeq -\sqrt{8}g_1(t)\alpha_1(t)/\kappa$ and directly obtain the pulse given in Eq.~\eqref{eq:gshape1} in the main text.   

\section{Estimate of the state-transfer error under quasistatic noise}\label{app:ideal_transfer_error}

To estimate the transfer error under the influence of quasistatic noise, we focus on the limit $\tau_c\rightarrow \infty$ and $\kappa\gg g,|\xi_j|$, such that the cavity modes can be adiabatically eliminated (see also Appendix~\ref{app:CDD_error}).
The resulting dynamics of the reduced qubit state is then determined by an effective cascaded master equation as in Eq.~\eqref{eq:ME_cascaded}, but with a non-Hermitian Hamiltonian 
\begin{equation}\label{eq:B2}
\begin{split}
H_{\mathrm{nh}}^{(\rm q)}(t)
=\, & \sum_{j=1}^{2} \frac{\xi_j}{2}\sigma^{z}_{j}-\frac{i}{2}
 \Gamma_j(t)\sigma_j^+\sigma_j^- \\
&+i\sqrt{\Gamma_1(t)\Gamma_2(t)}\sigma_2^+\sigma_1^-
\end{split}
\end{equation}
and jump operator $J(t)=\sqrt{\Gamma_1(t)}\sigma_1^- -\sqrt{\Gamma_2(t)}\sigma_2^-$. Here $\Gamma_j(t)=4g_j^2(t)/\kappa$ are the effective, time-dependent decay rates.

Starting from a general superposition state in node 1, we make the ansatz 
$\ket{\Psi(t)}=\alpha_1(t)\ket{1,0}+\alpha_2(t)\ket{0,1}+\gamma(t)\ket{0,0}$ and define 
$\Delta\xi=(\xi_1-\xi_2)/2$ and $\bar\xi=(\xi_1+\xi_2)/2$. The amplitudes satisfy
\begin{equation}
\begin{aligned}
\dot\alpha_1(t)&=-\left[i\Delta\xi+\frac{\Gamma_1(t)}{2}\right]\alpha_1(t),\\
\dot\alpha_2(t)&=\left[i\Delta\xi-\frac{\Gamma_2(t)}{2}\right]\alpha_2(t)
+\sqrt{\Gamma_1(t)\Gamma_2(t)}\alpha_1(t),\\
\dot\gamma(t)&=i\bar\xi\,\gamma(t),
\end{aligned}
\label{eq:B3}
\end{equation}
and can be integrated using the transfer pulse
\begin{equation}  
\Gamma_1(t)=\Gamma
\begin{cases}
\dfrac{e^{\Gamma t}}{2-e^{\Gamma t}},&-T/2\le t<0,\\[1ex]
1,&0\le t\le T/2,
\end{cases}
\end{equation}
and $\Gamma_2(t)=\Gamma_1(-t)$. For a given noise realization, the amplitudes at the final time $t=T/2$ are 
\begin{eqnarray}
\alpha_1(T/2)&
= &\frac{e^{-i\Delta\xi T} e^{-\Gamma T/4}}{\sqrt{2-e^{-\Gamma T/2}}} \alpha_1(-T/2),\\
\alpha_2(T/2)&
=&\frac{e^{i\Delta\xi T} e^{-\Gamma T/4}}{\sqrt{2-e^{-\Gamma T/2}}} \alpha_2(-T/2) \nonumber \\
&&+\mathcal A_T(\Delta\xi) \alpha_1(-T/2),\\
\gamma(T/2) &=&e^{i\bar\xi T} \gamma(-T/2).
\label{eq:B4}
\end{eqnarray}
Here
\begin{equation}
\begin{aligned}
\mathcal A_T(\Delta\xi)
&=\frac{\Gamma}{(2-e^{-\Gamma T/2})}\int_{-T/2}^{T/2}dt\,e^{-\Gamma|t|}e^{-2i\Delta\xi t}
\end{aligned} \label{eq:B7}
\end{equation}
is the transfer amplitude, which is $|\mathcal A_T(\Delta\xi)|=1$ in the ideal case. In practice, deviations from this value arise both from a finite duration of the protocol and from frequency fluctuations. In the following, we estimate both contributions separately.

\subsubsection{Finite protocol time}
We first set $\xi_j=0$ and investigate the loss in the transfer fidelity that is associated with a finite duration of the pulses. To do so, we consider an equal superposition $|\mathcal{Q}\rangle=(|0\rangle+|1\rangle)/\sqrt{2}$ in node 1 and write the initial state of the total system as
\begin{equation}
|\Psi(-T/2)\rangle= \frac{1}{\sqrt{2}} |0,0\rangle +  \frac{\sqrt{1-p}}{\sqrt{2}} |\Psi_D\rangle +  \frac{\sqrt{p}}{\sqrt{2}} |\Psi_B\rangle. 
\end{equation}
Here, 
\begin{equation}
|\Psi_D\rangle =\sqrt{1-\frac{x}{2}} |1,0\rangle + \sqrt{\frac{x}{2}}|0,1\rangle
\end{equation}
with $x=e^{-\Gamma T/2}$ is the dark state at the initial time $t=-T/2$ and the bright state $|\Psi_B\rangle$ is its orthogonal complement. The overlap with the bright state $p= 2|\langle \Psi_B| \Psi(-T/2)\rangle|^2=x/2$ is exponentially suppressed, but nonvanishing, i.e., for $\alpha_2(-T/2)=0$ the dark-state condition cannot be satisfied exactly. 

Under otherwise ideal conditions, the component $~|0,0\rangle$ is unaffected by the transfer, while the dark state is mapped onto the transferred dark state
\begin{equation}
|\Psi_D\rangle \rightarrow |\Psi^T_D\rangle = \sqrt{\frac{x}{2}}  |1,0\rangle + \sqrt{1-\frac{x}{2}}|0,1\rangle.
\end{equation}
The component $|\Psi_B\rangle$ is affected by losses and will incoherently decay into the state $|0,0\rangle$. Therefore, the state of the qubits at time $t=T/2$ is approximately given by
\begin{equation}
\rho(T/2)\simeq |\tilde \Psi\rangle\langle \tilde \Psi| + \frac{p}{2}|0,0\rangle\langle 0,0|,
\end{equation}
where $|\tilde \Psi\rangle =(|0,0\rangle + \sqrt{1-p}|\Psi^T_D\rangle)/\sqrt{2}$. Using this state, the transfer fidelity evaluates to
\begin{equation}
\mathcal F= \frac{1}{2} + \frac{1}{2}\sqrt{(1-p)(1-x/2)} \simeq 1-\frac{x}{4}.\label{red_fid}
\end{equation}

\subsubsection{Frequency fluctuations}
In a next step, we assume that the protocol time is sufficiently long such that $e^{-\Gamma T/2}\rightarrow 0$. In this limit, but taking random frequency fluctuations into account, we obtain $\alpha_1(T/2)\simeq 0$ and
\begin{equation}
\alpha_2(T/2)\simeq \frac{1}{\sqrt2}\mathcal A_{\infty}(\Delta\xi), \qquad \gamma(T/2)=\frac{e^{i\bar\xi T}}{\sqrt2},
\end{equation}
where $\mathcal A_{\infty}(\Delta\xi)
=\Gamma^2/(\Gamma^2+4\Delta\xi^2)$.
For a given noise realization, the resulting transfer fidelity is given by 
\begin{equation}\label{eq:SingleRunFidelity}
\mathcal{F}=\frac12\left[
1+
\frac{\Gamma^2}{\Gamma^2+4\Delta\xi^2}
\cos(\bar\xi T)
\right].
\end{equation}
By focusing on the limit of weak noise, we can expand this result up to the lowest order in the small parameters, $|\Delta\xi|/\Gamma\ll 1$ and $|\bar\xi|T\ll1$, 
\begin{equation}
\mathcal F
\simeq
1-\frac{\bar\xi^{2}T^2}{4}-\frac{2\Delta\xi^2}{\Gamma^2},
\end{equation}
and take the average over different noise realizations with $\avg{\Delta\xi^2}=\avg{\bar\xi^{2}}=\sigma^2/2$. The resulting averaged transfer fidelity is then approximately given by 
\begin{equation}
\avg{\mathcal F}
\simeq
1-
\left(\frac{T}{2T_2^*}\right)^2
-\frac{2}{(\Gamma T_2^*)^2},
\end{equation}
where we used $\sigma=\sqrt2/T_2^*$. Since for the pulses of interest, $T\gg \Gamma^{-1}$, we can neglect the last term associated with relative frequency fluctuations, which only affects the population transfer. Combined with Eq.~\eqref{red_fid}, we then obtain the error estimate in Eq.~\eqref{eq:Error_undrivenN}.

\section{Estimate of the state-transfer error under CDD}\label{app:CDD_error}

In this Appendix, we estimate the transfer error under CDD in the bad-cavity and sideband-resolved regime, $g\ll \kappa \ll \Omega$. Our main goal is to evaluate the residual error that arises from a higher-order contribution of the frequency noise and from a small, but nonvanishing ratio $\kappa/\Omega$.   

\subsection{Effective master equation}\label{app:effective_ME}

Expressed in terms of the dressed operators, the full master equation of the system reads
\begin{equation}
\dot{\rho}
=
-i\sum_{j=1}^{2}
\left[\tilde{H}_j(t),\rho\right]
+
\mathcal{D}_{\rm casc}
[\sqrt{\kappa}a_1,\sqrt{\kappa}a_2]\rho,
\end{equation}
where $\tilde H_j(t)$ is specified in Eq.~\eqref{eq:CDD_full_intN}
and we set $\Delta_{\rm c}=\Omega$. In the limit $g\ll\kappa$,
we can eliminate the cavity modes and derive an effective master
equation for the reduced state of the qubits,
$\rho_{\rm q}={\rm Tr}_{\rm c}\{\rho\}$. After applying a Born--Markov
approximation, the general result of this adiabatic elimination is
\begin{equation}
\begin{split}
\label{eq:ME_rhoq_general}
\dot{\rho}_{\rm q}
&=
-\sum_{i,j} \int_0^\infty d\tau\,\\
&\times 
{\rm Tr}_{\rm c}
\left\{
\left[
\tilde H_i(t),
e^{\mathcal L_{\rm c}\tau}
\left[
\tilde H_j(t-\tau),
\rho_{\rm c}^0\otimes\rho_{\rm q}
\right]
\right]
\right\},
\end{split}
\end{equation}
where $\rho_{\rm c}^0$ is the photonic vacuum state and
$\mathcal L_{\rm c}\equiv
\mathcal D_{\rm casc}[\sqrt{\kappa}a_1,\sqrt{\kappa}a_2]$
describes the cavity dynamics.

To evaluate the expression in Eq.~\eqref{eq:ME_rhoq_general},
we keep in mind that $\tilde H_j(t)$ contains three terms that
oscillate at three different frequencies, $\nu=0,\Omega,2\Omega$.
For $\Omega\gg\kappa,g_j(t)$, any cross-terms in the double
commutator in Eq.~\eqref{eq:ME_rhoq_general} will result in
rapidly oscillating contributions that can be neglected. Further,
\begin{eqnarray}
{\rm Tr}_{\rm c}
\left\{
a_j e^{\mathcal L_{\rm c}\tau}
(a_j^\dagger\rho_{\rm c}^0)
\right\}
&=& e^{-\kappa\tau/2},
\\
{\rm Tr}_{\rm c}
\left\{
a_2 e^{\mathcal L_{\rm c}\tau}
(a_1^\dagger\rho_{\rm c}^0)
\right\}
&=& -\kappa\tau e^{-\kappa\tau/2},
\\
{\rm Tr}_{\rm c}
\left\{
a_2^\dagger e^{\mathcal L_{\rm c}\tau}
(\rho_{\rm c}^0 a_1)
\right\}
&=& -\kappa\tau e^{-\kappa\tau/2},
\end{eqnarray}
while all other cavity correlations vanish.  Under these assumptions, the final result for the effective
qubit master equation can be written as
\begin{align}
\label{eq:effective_ME_final}
\dot{\rho}_{\rm q}
& ={}
-i\left[
H^{(2)}_\xi(t)+H_{\rm AC}(t),\rho_{\rm q}
\right]
+
\mathcal D_{\rm casc}
[C_1^-,-C_2^-]\rho_{\rm q}
\nonumber\\
&+
\mathcal D_{\rm casc}
[C_1^+,e^{i\phi_+} C_2^+]\rho_{\rm q}
+
\mathcal D_{\rm casc}
[C_1^z,e^{i\phi_z}C_2^z]\rho_{\rm q},
\end{align}
where we have introduced the three jump operators
\begin{eqnarray}
C_j^-
&=&
\sqrt{\tilde\Gamma_j(t)}\,
\tilde\sigma_j^-,
\\
C_j^+
&=&
\sqrt{\frac{\tilde\Gamma_j(t) \kappa^2}
{\kappa^2+16\Omega^2}}\,
\tilde\sigma_j^+,
\\
C_j^z
&=&
\sqrt{\frac{\tilde\Gamma_j(t) \kappa^2}
{\kappa^2+4\Omega^2}}\,
\tilde\sigma_j^z,
\end{eqnarray}
with $\tilde\Gamma_j(t)=g_j^2(t)/\kappa$. The additional phases are $\phi_+=\pi+2\arctan(4\Omega/\kappa)$ and $\phi_z=\pi+2\arctan(2\Omega/\kappa)$.
The Hamiltonian in Eq.~\eqref{eq:effective_ME_final} contains a second-order correction from
the noise
\begin{align}\label{eq:SuppressedNoise}
H^{(2)}_\xi(t)
=
\sum_{j=1}^{2}
\frac{\xi_j^2(t)}{4\Omega}
\tilde\sigma_j^z,
\end{align}
as well as additional local AC-Stark effects from the off-resonant
interaction with the cavities,
\begin{align}
\label{eq:H_AC}
H_{\rm AC}(t)
=
-\sum_{j=1}^{2}
\frac{2\kappa\Omega\tilde\Gamma_j(t)}
{\kappa^2+16\Omega^2}\, 
|\tilde0\rangle_j\langle \tilde 0|.
\end{align}
These frequency shifts are deterministic and can be compensated by a small variation of the local Rabi frequency.  For $\kappa/\Omega\ll 1$, we obtain the approximate master equation in Eq.~\eqref{eq:effective_ME_final1}.

\subsection{Error estimates}\label{app:CDD_error_estimates}
Similar to the undriven case, the transfer will be affected by the finite duration of the transfer protocol and by the residual impact of the suppressed noise in Eq.~\eqref{eq:SuppressedNoise}. Both effects can be estimated in the limit $\kappa/\Omega\rightarrow 0$, following the analysis in Appendix~\ref{app:ideal_transfer_error}. The resulting error from a finite protocol time is 
\begin{equation}
\label{eq:finite_time_error_CDD}
\mathcal E_T
\simeq
\frac14 e^{-\Gamma T/8},
\end{equation}
keeping in mind that the effective decay rate of the dressed qubit states is reduced by a factor of four. To estimate the error from the quasistatic noise we can use Eq.~\eqref{eq:SingleRunFidelity}, but replacing $\xi_j(t)\rightarrow \xi^2_j(t)/(2\Omega)$ and $\Gamma\rightarrow \tilde \Gamma$. Up to the lowest nonvanishing order in the noise strength, the resulting error in a single run is 
\begin{equation}
\label{eq:noise_error_longT}
\mathcal E_\xi
\simeq
\frac{T^2}{64\Omega^2}
(\xi_1^2+\xi_2^2)^2
+
\frac{1}{8\tilde\Gamma^2\Omega^2}
(\xi_1^2-\xi_2^2)^2.
\end{equation}
For independent zero-mean Gaussian quasistatic
noise with $\langle\xi_j^2\rangle=\sigma^2$,
we use $\langle\xi_j^4\rangle=3\sigma^4$
and $\langle\xi_1^2\xi_2^2\rangle=\sigma^4$.
Averaging over the noise realizations gives
\begin{equation}
\langle\mathcal E_\xi\rangle
\simeq
\frac{\sigma^4T^2}{8\Omega^2}
+
\frac{\sigma^4}{2\tilde\Gamma^2\Omega^2}.\label{dephas_error_n}
\end{equation}
Again, we find that the error is dominated by the first term associated with the common fluctuations in both nodes and substituting $\sigma=\sqrt2/T_2^*$, we obtain the corresponding term in Eq.~\eqref{eq:Error_CDD}.

\subsubsection{Off-resonant sideband errors}

We now estimate the leading corrections to the ideal state-transfer
dynamics, which arise from a small but nonvanishing sideband ratio,
$\kappa/\Omega\ll1$. For this analysis, we ignore the AC-Stark term and the noise and write the effective master equation in Eq.~\eqref{eq:effective_ME_final} as
\begin{equation}
\label{eq:perturbative_ME}
\dot{\rho}_{\rm q}(t)
=
\left[
\mathcal L_0(t)+\delta\mathcal L(t)
\right]\rho_{\rm q}(t),
\end{equation}
where
\begin{equation}
\label{eq:L0}
\mathcal L_0(t)\rho
=
\mathcal D_{\rm casc}\left[\sqrt{\tilde\Gamma_1(t)} \tilde \sigma_1^-,-\sqrt{\tilde\Gamma_2(t)} \tilde \sigma_2^-\right]\rho
\end{equation}
describes the ideal transfer. Up to order $(\kappa/\Omega)^2$, 
\begin{equation}
\begin{split} 
\label{eq:L_off_expansion}
\delta\mathcal L(t)
=
&\frac{\kappa^2}{4\Omega^2}\mathcal D_{\rm casc}
\left[
\sqrt{\tilde\Gamma_1(t)}\,\tilde\sigma_1^z,
\sqrt{\tilde\Gamma_2(t)}\,\tilde\sigma_2^z
\right]\\
&+
\frac{\kappa^2}{16\Omega^2}\mathcal D_{\rm casc} \left[
\sqrt{\tilde\Gamma_1(t)}\,\tilde\sigma_1^+,
\sqrt{\tilde\Gamma_2(t)}\,\tilde\sigma_2^+
\right]
\end{split}
\end{equation}
accounts for the corrections from the two off-resonant sidebands. 

Similarly, we can expand the density matrix up to order $(\kappa/\Omega)^2$ and approximate it as
\begin{equation}
\label{eq:rho_perturbative_expansion}
\rho_{\rm q}(t)
=
\rho_0(t)
+\delta\rho(t),
\end{equation}
where $\dot{\rho}_0(t)=\mathcal L_0(t)\rho_0(t)$. The correction $\delta\rho(t)$ satisfies 
\begin{equation}
\label{eq:rho_perturbative_expansion}
\delta\dot \rho(t) =\mathcal{L}_0(t) \delta \rho(t)+\delta\mathcal L(t) \rho_0(t),
\end{equation}
up to order $(\kappa/\Omega)^2$. Assuming an initial state $(|\tilde 0\rangle +|\tilde 1\rangle)/\sqrt{2}$ and a perfectly transferred state $\rho_0(T/2)$, the resulting error from the sidebands is given by
\begin{equation}
\mathcal{E}_\kappa \simeq - \left.{\rm Re}\{ \delta \rho_{ac} + \delta\rho_{bd} \}\right|_{t=T/2},
\end{equation}
where the matrix elements are taken in the joint basis $\{|a\rangle, |b\rangle,|c\rangle,|d\rangle\}=\{|\tilde 0\tilde 0\rangle,|\tilde 1\tilde 0\rangle,|\tilde 0\tilde 1\rangle,|\tilde 1\tilde 1\rangle\}$.

We first consider the error associated with the jump operators $\tilde \sigma_j^z$. We write $\delta\rho_z(t)=(\kappa^2/4\Omega^2)X(t)$, where the operator $X$ has only non-zero matrix elements $x_{\mu\nu}=\langle \mu|X| \nu\rangle$ for $\mu,\nu=a,b,c$. The resulting equations of motion for these matrix elements are
\begin{align}
\label{eq:z_x01}
\dot x_{ab}(t)
&=
-\frac{\tilde\Gamma_1(t)}{2}x_{ab}(t)
-\sqrt{2}\tilde\Gamma_1(t)\alpha_1(t),
\\
\label{eq:z_x02}
\dot x_{ac}(t)
&=
-\frac{\tilde\Gamma_2(t)}{2}x_{ac}(t)
+\sqrt{\tilde\Gamma_1(t)\tilde\Gamma_2(t)}\,x_{ab}(t) \nonumber\\
&\quad\, -\sqrt{2}\tilde\Gamma_2(t)\alpha_2(t),
\end{align}
with $x_{ab}(-T/2)=x_{ac}(-T/2)=0$. These equations can be solved using the pulses $\tilde \Gamma_j(t)$ and the zeroth-order transfer amplitudes $\alpha_j(t)$
from Appendix~\ref{app:ideal_transfer_error}. In the long-transfer limit $\tilde\Gamma T\gg1$, we obtain $x_{ac}(T/2)\simeq-2$ and 
\begin{equation}
\label{eq:error_z_sideband}
\mathcal{E}_\kappa^{z}
=
-\frac{\kappa^2}{4\Omega^2}
\operatorname{Re}\{x_{ac}(T/2)\}
\simeq\frac{\kappa^2}{2\Omega^2}.
\end{equation}

A similar analysis can be applied to the second contribution associated with the jump operators $\tilde \sigma_j^+$. This channel also populates the $|\tilde 1\tilde 1\rangle$ state and therefore the analysis is a bit lengthy and not explicitly carried out here. The result is a transfer error  
\begin{equation}
\label{eq:error_p_sideband}
\mathcal{E}_\kappa^{+}
=
-\frac{\kappa^2}{16\Omega^2}
\operatorname{Re}\{x_{ac}(T/2)+ x_{bd}(T/2)\}
\simeq  0.143 \frac{\kappa^2}{\Omega^2},
\end{equation}
which, together with Eq.~\eqref{eq:finite_time_error_CDD},~\eqref{dephas_error_n},~\eqref{eq:error_z_sideband}, gives the total transfer error in 
Eq.~\eqref{eq:Error_CDD}.

\section{Estimate of the state-transfer error
under PDD}\label{app:PDD_error}

In this appendix, we outline the derivation of the expected transfer error under PDD.  
In the following, we consider a periodic modulation consisting of $N$ segments of duration
$\tau=T/N$. During the first half of each segment the cavity-mediated rates
are switched on, while during the second half they are switched off.
Simultaneously, the sign of the quasistatic frequency shifts is reversed.
During the ON interval the amplitudes therefore obey Eq.~\eqref{eq:B3},
whereas during the OFF interval $\Gamma_j(t)=0$ and
$\xi_j\rightarrow-\xi_j$.

\subsubsection{Frequency fluctuations and finite transfer time}

Introducing the vector $\mathbf c(t)=(\alpha_1(t),
\alpha_2(t),\gamma(t))^T$,
we write $\dot{\mathbf c}(t)=M(t)\mathbf c(t)$, with
\begin{equation}
M_{\rm on}(t)=D(t)+\Xi,
\qquad
M_{\rm off}=-\Xi, \label{modulation}
\end{equation}
denoting the dynamical matrix during the ON and OFF periods, respectively. Here,
\begin{equation}
D(t)=
\begin{pmatrix}
-\Gamma_1(t)/2&0&0\\
\sqrt{\Gamma_1(t)\Gamma_2(t)}&-\Gamma_2(t)/2&0\\
0&0&0
\end{pmatrix},
\end{equation}
and, under the quasistatic approximation, 
\begin{equation}
\Xi=
\begin{pmatrix}
-i\Delta\xi&0&0\\
0&i\Delta\xi&0\\
0&0&i\bar\xi
\end{pmatrix}.
\end{equation}
We assume that the pulse spacing is short compared to both the transfer
dynamics and the noise-induced evolution, such that
$\Gamma_j\tau,|\xi_j|\tau\ll1$. Also, we assume that the decay rates are approximately constant during a
single segment. The propagator over one complete ON--OFF segment is then
\begin{equation}
\begin{split}
U_{\rm cyc}(t)
&=
e^{M_{\rm off}\tau/2}
e^{M_{\rm on}(t)\tau/2}\\
&=
e^{-\Xi\tau/2}e^{[D(t)+\Xi]\tau/2} = e^{M_{\rm eff}(t)\tau}.
\end{split}
\end{equation}
Using the Baker--Campbell--Hausdorff formula, the effective generator can be expanded up to second order in $\tau$,
\begin{equation}
\begin{aligned}
&M_{\rm eff}(t)
={}
\frac{D(t)}{2}
-\frac{\tau}{8}[\Xi,D(t)]
\\
&+
\frac{\tau^2}{96}
\left(
[D(t),[\Xi,D(t)]]
+
2[\Xi,[\Xi,D(t)]]
\right)
+\mathcal O(\tau^3),
\end{aligned}
\label{eq:Meff_mod}
\end{equation}
and approximated as
\begin{equation}
M_{\rm eff}(t)
=
\begin{pmatrix}
-\Gamma^{\rm eff}_1(t)/2&0&0\\[0.5ex]
\sqrt{\Gamma^{\rm eff}_1(t)\Gamma^{\rm eff}_2(t)}G(t)
&-\Gamma^{\rm eff}_2(t)/2&0\\[1ex]
0&0&0
\end{pmatrix}.
\end{equation}
Here, $\Gamma_j^{\rm eff}(t)=\Gamma_j(t)/2$ and
\begin{equation}
G(t)
=
1-\frac{i\Delta\xi\tau}{2}
-\frac{\Delta\xi^2\tau^2}{6}
+
\frac{i\Delta\xi[\Gamma_1(t)-\Gamma_2(t)]\tau^2}{48}.
\label{eq:G_mod}
\end{equation}
Notice that the modulation has two effects. First, because the transfer is
active only during half of each segment, the effective rates are reduced by a
factor of two. Second, while the
common frequency shift $\bar\xi$ is exactly refocused at the end of every
segment, the differential frequency fluctuations that appear in the
term $G(t)$ still affect the transferred amplitude $\alpha_2(t)$. 

For sufficiently short pulse intervals, we can treat $M_{\rm eff}(t)$ as the generator for the continuous evolution of the state amplitudes, which satisfy $\dot\gamma(t)=0$ and
\begin{equation}
\begin{aligned}
\dot\alpha_1(t)
&=
-\frac{\Gamma_1^{\rm eff}(t)}{2}\alpha_1(t),
\\
\dot\alpha_2(t)
&=
-\frac{\Gamma_2^{\rm eff}(t)}{2}\alpha_2(t)
+
G(t)
\sqrt{\Gamma_1^{\rm eff}(t)\Gamma_2^{\rm eff}(t)}
\,\alpha_1(t). 
\end{aligned}
\label{eq:mod_amplitudes}
\end{equation}
We emphasize that these effective equations reproduce the dynamics at
stroboscopic times $t=n\tau$. We solve these equations using the initial conditions
$\alpha_1(-T/2)=\gamma(-T/2)=1/\sqrt{2}$ and $\alpha_2(-T/2)=0$, and the effective
rates
\begin{equation}
\Gamma_1^{\rm eff}(t)=\Gamma_{\rm eff}
\begin{cases}
\dfrac{e^{\Gamma_{\rm eff} t}}
{2-e^{\Gamma_{\rm eff} t}},
&-T/2\le t<0,\\[1ex]
1,&0\le t\le T/2,
\end{cases}
\end{equation}
and $\Gamma_2^{\rm eff}(t)=\Gamma_1^{\rm eff}(-t)$, where $\Gamma_{\rm eff}=\Gamma/2$.

Since $\alpha_1(t)$ and $\Gamma^{\rm eff}_j(t)$ are real and $\mathcal{F}=1/2+ {\rm Re}\{\alpha_2(T/2)\}
/\sqrt{2}$, it is enough to consider the equation for the real part of $\alpha_2$. Since
\begin{equation}
{\rm Re}\{G\}
=
1-\frac{\Delta\xi^2\tau^2}{6}
\end{equation}
is time-independent, the result follows directly from the noise-free solution and we obtain
\begin{equation}
\mathcal F
=
\frac12
+
\frac{1-x}{2-x}
\left(
1-\frac{\Delta\xi^2\tau^2}{6}
\right)
\end{equation}
with $x=e^{-\Gamma_{\rm eff}T/2}$. For $x\ll1$ and $|\Delta\xi|\tau\ll1$ and using
$\avg{\Delta\xi^2}=1/(T_2^*)^2$ and $\tau=T/N$, the resulting error reads
\begin{equation}
\avg{\mathcal E}
\simeq
\frac{e^{-\Gamma_{\rm eff}T/2}}{4}
+
\frac{1}{12}
\left(
\frac{T}{NT_2^*}
\right)^2.
\end{equation}

\subsubsection{Population loss}

The ON--OFF modulation introduces an additional source of error through
the transient evolution of the cavity modes, during which the cavity dark-state
condition $\beta_s(t)=0$ is generally not maintained. From Appendix~\ref{app:pulses}, and assuming the relation $g_2(t)\alpha_2(t)=g_1(t)\alpha_1(t)$, the symmetric and antisymmetric cavity amplitudes obey
\begin{subequations}\label{symm_asymm_eqns}
\begin{align} 
\dot{\beta}_s
&=-\kappa\beta_s-\frac{\kappa}{2}\beta_a
-\sqrt{2}\,g_1\alpha_1,\\
\dot{\beta}_a
&=\frac{\kappa}{2}\beta_s.
\end{align}
\end{subequations}
Except at the switching times, $g_1$ and $\alpha_1$ vary slowly compared to the
cavity relaxation timescale $\kappa^{-1}$. Their instantaneous values
therefore determine the quasi-steady cavity amplitudes for the ON and OFF intervals of duration $\tau/2$, $\beta_{s,a}^{\rm qs,OFF}=0$ and
\begin{equation}
\beta_s^{\rm qs,ON}=0,
\qquad
\beta_a^{\rm qs,ON}
=-\frac{2\sqrt{2}\,g_1\alpha_1}{\kappa}.
\end{equation}
Since \(\kappa\tau/2\gg1\), the cavity amplitudes reach their quasi-steady values before each switching event. We therefore take \(\beta_s=0\) immediately after every switch, while \(\beta_a=0\) at the start of each ON interval and \(\beta_a=\beta_a^{\rm qs,ON}\) at the start of each OFF interval.

For simplicity, we assume $g_1$ and $\alpha_1$ to be constant during an interval. Then, during an interval starting at $t_0$, $\beta_s$ obeys
\begin{equation}
\ddot{\beta}_s+\kappa\dot{\beta}_s+\frac{\kappa^2}{4}\beta_s=0,
\end{equation}
with initial conditions $\beta_s(t_0)=0$ and a varying $\dot{\beta}_s(t_0)$. The solution reads
\begin{equation}
\beta_s(t)=\dot{\beta}_s(t_0)(t-t_0)e^{-\kappa(t-t_0)/2},
\end{equation}
and the probability of photon loss during an interval of duration $\tau/2 \gg \kappa^{-1}$ is
\begin{equation}
P_{\rm loss}(t_0)
=2\kappa\int_{t_0}^{t_0+\tau/2}|\beta_s(t)|^2\,dt\approx \frac{4}{\kappa^2}|\dot{\beta}_s(t_0)|^2.
\end{equation}
Finally, we obtain $\dot{\beta}_s(t_0)$ by evaluating Eq.~\eqref{symm_asymm_eqns} at $t_0$. At the beginning of every OFF interval,
\begin{equation}
\dot{\beta}_s(t_0)= - \frac{\kappa}{2}\beta_a(t_0)=\sqrt{2}g_1 (t_0^-)\alpha_1(t_0^-)
\end{equation}
and
\begin{equation}
\dot{\beta}_s(t_0)
= -\sqrt{2}\,g_1(t_0^+)\alpha_1(t_0^+)
\end{equation}
at the beginning of every ON interval.

Combining the ON and OFF contributions and neglecting the variation
of $g_1\alpha_1$ within each segment, the total photon loss probability can be written as a function of the effective amplitudes in Eqs.~\eqref{eq:mod_amplitudes}
\begin{equation}
P_{\rm loss}\approx \frac{8}{\kappa}
\sum_{i=1}^{N}\Gamma_1^{\rm eff}(t_i)|\alpha_1(t_i)|^2
\simeq \frac{2\Gamma_{\rm eff}}{\kappa}
\sum_{i=1}^{N}e^{-\Gamma_{\rm eff}|t_i|},
\end{equation}
where we have neglected finite-duration corrections,
assuming $x=e^{-\Gamma_{\rm eff}T/2}\ll1$.
For odd $N=2m+1$ and symmetric sampling times $t_j=j\tau$,
with $\tau=T/N$, the geometric series gives
\begin{equation}
\sum_{j=-m}^{m}e^{-\Gamma_{\rm eff}|t_j|}
=1+\frac{2(1-e^{-\Gamma_{\rm eff}m\tau})}
{e^{\Gamma_{\rm eff}\tau}-1}
\simeq \frac{2}{\Gamma_{\rm eff}\tau},
\end{equation}
where the last approximation assumes
$\Gamma_{\rm eff}\tau\ll1$ and $\Gamma_{\rm eff}T/2\gg1$.
Consequently,
\begin{equation}
P_{\rm loss}\simeq \frac{4N}{\kappa T}.
\end{equation}
The final state that accounts for incoherent decay with unconditional probability $P_{\rm loss}$ is
\begin{equation}
\rho\simeq |\tilde \Psi\rangle\langle \tilde \Psi| + P_{\rm loss}|0,0\rangle\langle 0,0|,
\end{equation}
where $|\tilde \Psi\rangle =(|0,0\rangle + \sqrt{1-2P_{\rm loss}}|0,1\rangle)/\sqrt{2}$. Note that ${\rm Tr}\{\rho\}=1$ and ${\rm Tr}\{\rho |0,0\rangle\langle 0,0|\}=0.5+P_{\rm loss}$ as expected. The transfer fidelity is then
\begin{equation}
\mathcal F= \frac{1}{2} + \frac{1}{2}\sqrt{(1-2P_{\rm loss})} \simeq 1-\frac{2N}{\kappa T}.
\end{equation}

\end{document}